\PassOptionsToPackage{unicode}{hyperref}
\PassOptionsToPackage{hyphens}{url}
\documentclass[
  11pt,
]{article}
\usepackage{xcolor}
\usepackage[margin=1in]{geometry}
\usepackage{amsmath,amssymb}
\usepackage{iftex}
\ifPDFTeX
  \usepackage[T1]{fontenc}
  \usepackage[utf8]{inputenc}
  \usepackage{textcomp} % provide euro and other symbols
\else % if luatex or xetex
  \usepackage{unicode-math} % this also loads fontspec
  \defaultfontfeatures{Scale=MatchLowercase}
  \defaultfontfeatures[\rmfamily]{Ligatures=TeX,Scale=1}
\fi
\usepackage{lmodern}
\ifPDFTeX\else
\fi
\IfFileExists{upquote.sty}{\usepackage{upquote}}{}
\IfFileExists{microtype.sty}{% use microtype if available
  \usepackage[]{microtype}
  \UseMicrotypeSet[protrusion]{basicmath} % disable protrusion for tt fonts
}{}
\makeatletter
\@ifundefined{KOMAClassName}{% if non-KOMA class
  \IfFileExists{parskip.sty}{%
    \usepackage{parskip}
  }{% else
    \setlength{\parindent}{0pt}
    \setlength{\parskip}{6pt plus 2pt minus 1pt}}
}{% if KOMA class
  \KOMAoptions{parskip=half}}
\makeatother
\usepackage{color}
\usepackage{fancyvrb}

\DefineVerbatimEnvironment{Highlighting}{Verbatim}{commandchars=\\\{\}}
\usepackage{framed}
\definecolor{shadecolor}{RGB}{248,248,248}
\newenvironment{Shaded}{\begin{snugshade}}{\end{snugshade}}

\newcommand{\AttributeTok}[1]{\textcolor[rgb]{0.13,0.29,0.53}{#1}}

\newcommand{\DecValTok}[1]{\textcolor[rgb]{0.00,0.00,0.81}{#1}}

\newcommand{\FunctionTok}[1]{\textcolor[rgb]{0.13,0.29,0.53}{\textbf{#1}}}

\newcommand{\NormalTok}[1]{#1}

\newcommand{\OtherTok}[1]{\textcolor[rgb]{0.56,0.35,0.01}{#1}}

\newcommand{\SpecialCharTok}[1]{\textcolor[rgb]{0.81,0.36,0.00}{\textbf{#1}}}

\newcommand{\StringTok}[1]{\textcolor[rgb]{0.31,0.60,0.02}{#1}}

\usepackage{longtable,booktabs,array}
\usepackage{calc} % for calculating minipage widths
\usepackage{etoolbox}
\makeatletter
\patchcmd\longtable{\par}{\if@noskipsec\mbox{}\fi\par}{}{}
\makeatother
\IfFileExists{footnotehyper.sty}{\usepackage{footnotehyper}}{\usepackage{footnote}}
\makesavenoteenv{longtable}
\usepackage{graphicx}
\makeatletter
\newsavebox\pandoc@box
\newcommand*\pandocbounded[1]{% scales image to fit in text height/width
  \sbox\pandoc@box{#1}%
  \Gscale@div\@tempa{\textheight}{\dimexpr\ht\pandoc@box+\dp\pandoc@box\relax}%
  \Gscale@div\@tempb{\linewidth}{\wd\pandoc@box}%
  \ifdim\@tempb\p@<\@tempa\p@\let\@tempa\@tempb\fi% select the smaller of both
  \ifdim\@tempa\p@<\p@\scalebox{\@tempa}{\usebox\pandoc@box}%
  \else\usebox{\pandoc@box}%
  \fi%
}
\def\fps@figure{htbp}
\makeatother
\providecommand{\tightlist}{%
  \setlength{\itemsep}{0pt}\setlength{\parskip}{0pt}}
\usepackage[]{natbib}
\usepackage{amssymb}
\usepackage{bookmark}
\IfFileExists{xurl.sty}{\usepackage{xurl}}{} % add URL line breaks if available
\hypersetup{
  pdftitle={Blocked Cross-Validation for Generalized Additive Extreme Value Models of Dependent Data},
  hidelinks,
  pdfcreator={LaTeX via pandoc}}

\title{Blocked Cross-Validation for Generalized Additive Extreme Value Models of Dependent Data}
\author{Benjamin D. Youngman\\
Department of Mathematics and Statistics, University of Exeter, UK\\
\href{mailto:b.youngman@exeter.ac.uk}{\nolinkurl{b.youngman@exeter.ac.uk}}}
\date{November 2026}

\begin{document}
\maketitle
\begin{abstract}
Generalized additive model forms let the parameters of extreme value
distributions vary with covariates, and their smoothing parameters
are typically estimated by restricted maximum likelihood (REML).
Environmental extremes are rarely independent, and REML then
smooths too little. Smoothing parameters are estimated here by
blocked cross-validation, in which folds comprise approximately
independent clusters, such as years. As the support of extreme value
distributions depends on their parameters, a training fit can exclude
validation data, whose likelihood is then zero. This is overcome by giving
validation data a small weight in each training fit, so that the criterion
is finite and smooth, and its gradient requires only first and second
derivatives of the log-likelihood. The same clusters give a one-step
jackknife covariance matrix with an allowance for smoothing bias, so
no model for dependence is required. In simulations of spatially dependent annual
maxima, blocked cross-validation reduced the root mean squared
error of 100-year return level estimates by 7\% to 9\% relative to REML.
Where the support constrained training fits, alternatives either gave no
estimates or were less accurate, whereas small validation weights were reliable. The
approach is implemented in the R package evgam and applied to annual
maximum precipitation over Colorado.
\end{abstract}


\section{Introduction}\label{sec-intro}

This work intends to provide a simple and robust approach to estimating the
smoothness of generalized additive model (GAM) forms for extreme value
distribution parameters when data are dependent. GAM forms are now
routinely used to capture variation in the generalized extreme value (GEV)
and generalized Pareto distribution (GPD) parameters with covariates; see,
e.g., \citet{chavez2005} and \citet{youngman2019}. By coupling GAM forms with
the restricted maximum likelihood (REML) approach to inference of
\citet{wood2011} and \citet{wood2016}, \citet{youngman2019} and \citet{youngman2022} offer objective and
relatively fast estimation of such forms for extreme-value model, which
is implemented in the package evgam \citep{evgam} for R \citep{rcore}.

Environmental extremes are rarely independent. Exceedances of a
high threshold by daily rainfall or wind gusts tend to occur in clusters,
and annual maxima at nearby locations are often caused by the same weather
systems. Modeling such dependence is typically difficult, and so a common
pragmatic choice is to base inference on the \emph{independence likelihood},
i.e., the product of marginal densities, and then to adjust uncertainty
estimates \citep{lindsay1988, chandler2007, varin2011}. Estimates are then
consistent but, without adjustment, the information in the data is
overstated, so that standard errors are too small and nominal 95\%
confidence intervals can have coverage far below 95\%. When using GAM forms,
smoother parameter estimation can also be affected, as REML estimation
typically assumes independence. Undersmoothing is a common consequence of
this model mis-specification \citep{opsomer2001}.

Cross-validation can help combat undersmoothing as it relies on out-of-sample
predictive performance, which is often what matters in practice. However,
to perform reliably it requires that validation data are independent of
training data. \citet{wood2026ncv} shows how a broad class of such criteria, termed
neighborhood cross-validation (NCV), can be computed and optimized efficiently
for quadratically penalized models, by approximating each fit to data with a
neighborhood omitted by a single Newton step from the fit to all data, and
shows that omitting a neighborhood of each datum avoids the undersmoothing
that short-range autocorrelation otherwise causes. This work considers the
case, common for environmental extremes, in which data partition into
approximately independent clusters, such as years, but in which dependence
within clusters may be strong and long-range, such as between all
locations of a network in the same year. Smoothing parameters are then
estimated by blocked cross-validation, in which folds comprise entire
clusters \citep{roberts2017}, which is the special case of NCV in which the omitted
and predicted are the same and define clusters.

Here, where interest lies in fitting extreme value distributions, a robust
cross-validation approach must also allow that distributions can have a
finite upper endpoint. If ignored, cross-validation can become unreliable
because validation data could exceed an upper endpoint estimated from
training data. This is evident from the simulation study of Section
\ref{sec-sim}.

This work proposes a simple and intuitive approach to reliable estimation
of smoothing parameters when estimating extreme value distributions that
uses all data to estimate distributions, but gives validation a small weight,
\(\epsilon\). This ensures that they are below the estimated distribution's
upper end-point, and in turn that their predictive likelihood is non-zero.
Using a small weight, as opposed to a zero weight, avoids parameter estimates
lying on boundaries, and gives a differentiable cross-validation objective
which can additionally be analytically calculated. Similarly to NCV, and unlike
REML, this gradient requires only first and second derivatives of the
log-likelihood. Small validation weights are compared with zero weights,
i.e.~\(\epsilon = 0\), and also with one-step and few-step approximations to
training fits, including that of \citet{wood2026ncv}, which replaces the validation
loss by a quadratic approximation. In this work, the same clusters used for
cross-validation are also used to give reliable uncertainty estimates, through
a cluster-based sandwich covariance matrix, a one-step jackknife version of
it, and the latter with an allowance for smoothing bias. The blocked cross-validation
approach described in Section \ref{sec-cv} is implemented in the R package evgam, and so is available for all of
its extreme value distributions, and is assessed for extremes through
simulation, including against NCV, and an application. The small-weight adjustment
of Section \ref{sec-weights} is available for the GEV distribution
and GPD.

The next section outlines GAM forms for extreme value distribution
parameters and their estimation by REML. Section \ref{sec-cv} then
introduces blocked cross-validation for smoothing parameter estimation,
with small validation weights, and Section \ref{sec-uq} uncertainty
quantification under dependence. Implementation with evgam is described in
Section \ref{sec-software}. Section \ref{sec-sim} gives simulation studies
that focus on performance in extreme value analyses. Section
\ref{sec-application} presents an application to return-level estimation
for annual maximum precipitation in Colorado. The work is
summarized in Section \ref{sec-discussion}. Computational details are
given in Appendix \ref{app-cv}, further details of the implementation in
evgam in Appendix \ref{supp-software}, further simulation results in
Appendix \ref{supp-variants}, and simulation studies of threshold excesses
in Appendix \ref{supp-gpd}.

\section{Generalized additive extreme value models}\label{sec-model}

Let \(Y(\boldsymbol x)\) denote a random variable
indexed by covariate \(\boldsymbol x\). For annual maxima, for example, assume
that \(Y(\boldsymbol x) \sim GEV(\mu(\boldsymbol x), \psi(\boldsymbol x),
\xi(\boldsymbol x))\), and for excesses of a high threshold \(u(\boldsymbol x)\)
that \(Y(\boldsymbol x) - u(\boldsymbol x) \mid Y(\boldsymbol x) >
u(\boldsymbol x) \sim GPD(\psi_u(\boldsymbol x), \xi(\boldsymbol x))\).
Parameters are related via fixed link functions to \(\eta_*(\boldsymbol x)\),
e.g., \(\mu(\boldsymbol x) = \eta_\mu(\boldsymbol x)\),
\(\log\psi(\boldsymbol x) = \eta_\psi(\boldsymbol x)\) and
\(\xi(\boldsymbol x) = \eta_\xi(\boldsymbol x)\), where \(\eta_*(\boldsymbol x)\)
has basis representation
\[
\eta_*(\boldsymbol x) = \beta_0 + \sum_{k=1}^K \sum_{d=1}^{D_k}
  \beta_{kd} b_{kd}(\boldsymbol x) = \mathbf x^\top \boldsymbol\beta,
\]
with \(\beta_{kd}\) and \(b_{kd}\) basis coefficients and functions,
respectively, and \(\mathbf x^\top\) a row of a design matrix \(\mathbf X\). Let
\[
\ell(\boldsymbol\beta) = \sum_{i=1}^n \log f_*(y_i; \boldsymbol\beta)
\]
be the log-likelihood for data \(\boldsymbol y = \{y_1, \ldots, y_n\}\) with
corresponding covariates \(\{\boldsymbol x_1, \ldots, \boldsymbol x_n\}\), where
\(\boldsymbol\beta\) stacks the coefficients for all parameters and \(f_*\)
denotes the model's density function, e.g., \(f_{\mathrm{GEV}}\) evaluated at
\(\mu(\boldsymbol x_i)\), \(\psi(\boldsymbol x_i)\) and \(\xi(\boldsymbol x_i)\).

Smoothness is controlled through penalties on \(\boldsymbol\beta\). Let
\begin{equation}
\ell(\boldsymbol\beta, \boldsymbol\lambda) =
  \ell(\boldsymbol\beta) -
  \frac12 \boldsymbol\beta^\top \mathbf S_{\boldsymbol\lambda}
  \boldsymbol\beta,
\qquad
\mathbf S_{\boldsymbol\lambda} = \sum_{k=1}^K \lambda_k \mathbf S_k,
\label{eq:penlik}
\end{equation}
be the penalized log-likelihood, where
\(\boldsymbol\lambda = (\lambda_1, \ldots, \lambda_K)\) are smoothing
parameters and \(\mathbf S_k\) are penalty matrices, which are determined by
the chosen basis functions. Write
\(\rho_k = \log\lambda_k\) and let
\(\hat{\boldsymbol\beta}_{\boldsymbol\lambda}\) maximize
\(\ell(\boldsymbol\beta, \boldsymbol\lambda)\) for given \(\boldsymbol\lambda\). Then
\(\hat{\boldsymbol\beta}_{\boldsymbol\lambda}\) satisfies
\begin{equation}
\nabla\ell(\hat{\boldsymbol\beta}_{\boldsymbol\lambda}) -
  \mathbf S_{\boldsymbol\lambda}\hat{\boldsymbol\beta}_{\boldsymbol\lambda}
  = \mathbf 0.
\label{eq:score}
\end{equation}
Let
\(\mathbf H(\hat{\boldsymbol\beta}_{\boldsymbol\lambda}) =
-\nabla\nabla^\top\ell(\boldsymbol\beta, \boldsymbol\lambda)
|_{\boldsymbol\beta = \hat{\boldsymbol\beta}_{\boldsymbol\lambda}}\),
henceforth \(\mathbf H\), and
\(\mathbf H_0 = -\nabla\nabla^\top\ell(\boldsymbol\beta)
|_{\boldsymbol\beta = \hat{\boldsymbol\beta}_{\boldsymbol\lambda}}\), so that
\(\mathbf H = \mathbf H_0 + \mathbf S_{\boldsymbol\lambda}\).

If the penalty is viewed as an improper Gaussian prior for
\(\boldsymbol\beta\), then \(\mathbf V_p = \mathbf H^{-1}\) is the Bayesian
covariance matrix of \(\boldsymbol\beta\) \citep{wahba1990, wood2016}. Let
\begin{equation}
\ell(\boldsymbol\lambda) =
  \ell(\hat{\boldsymbol\beta}_{\boldsymbol\lambda}, \boldsymbol\lambda) +
  \frac12\log|\mathbf S_{\boldsymbol\lambda}|_+ -
  \frac12\log|\mathbf H(\hat{\boldsymbol\beta}_{\boldsymbol\lambda})| +
  \text{constant},
\label{eq:reml}
\end{equation}
be the restricted log-likelihood, which, following \citet{wood2011}, results from
integrating \(\boldsymbol\beta\) out using Laplace's method \citep{tierney1986},
and where \(|\mathbf S_{\boldsymbol\lambda}|_+\) denotes the product of
positive eigenvalues of \(\mathbf S_{\boldsymbol\lambda}\). Smoothing parameter
estimates, \(\hat{\boldsymbol\lambda}\), maximize \(\ell(\boldsymbol\lambda)\). Fitting a
model therefore involves inner iterations, which give
\(\hat{\boldsymbol\beta}_{\boldsymbol\lambda}\) for given \(\boldsymbol\lambda\),
and outer iterations, which give \(\hat{\boldsymbol\lambda}\).

Often data are dependent, which results in \(\ell(\boldsymbol\beta)\) being
mis-specified. Instead, it is an independence likelihood and its curvature
can overstate the information in the data. If it does, REML tends
to give \(\hat{\boldsymbol\lambda}\) that are too small.

\section{Blocked cross-validation}\label{sec-cv}

\subsection{Cross-validation log-likelihood}\label{cross-validation-log-likelihood}

Suppose that data can be partitioned into \(C\) clusters, such that data within
clusters may be dependent, but that data in different clusters are
approximately independent. Clusters might, for example, be calendar years
of daily data, or years of annual maxima observed at a network of
locations. Clusters are then assigned to folds; let
\(\mathcal V_1, \ldots, \mathcal V_M\) denote the indices of data in each
fold, so that each fold comprises entire clusters. For fold \(m\), let
\[
\ell_{(m)}(\boldsymbol\beta) =
  \sum_{i \in \mathcal V_m} \log f_*(y_i; \boldsymbol\beta)
\quad\text{and}\quad
\ell_{(-m)}(\boldsymbol\beta) =
  \sum_{i \notin \mathcal V_m} \log f_*(y_i; \boldsymbol\beta)
\]
denote validation and training log-likelihoods, respectively, and let
\(\hat{\boldsymbol\beta}_{\boldsymbol\lambda}^{(-m)}\) denote a training fit,
which is defined in Section \ref{sec-weights}. Then let
\begin{equation}
\ell_{\mathrm{CV}}(\boldsymbol\lambda) =
  \sum_{m=1}^M
  \ell_{(m)}\bigl(\hat{\boldsymbol\beta}_{\boldsymbol\lambda}^{(-m)}\bigr),
\label{eq:cv}
\end{equation}
be the blocked cross-validated log-likelihood, and let
\(\hat{\boldsymbol\lambda}\) denote the values of \(\boldsymbol\lambda\) at
which it is maximized. Log-likelihood \(\ell_{\mathrm{CV}}(\boldsymbol\lambda)\) is the logarithmic score
\citep{gneiting2007} of each training fit's predictive distribution for held-out
clusters, summed over folds. Folds may comprise single clusters, i.e.,
\(M = C\), which gives leave-one-cluster-out cross-validation, or, following
\citet{arlot2010}, may be formed by specifying a ratio of training to validation data
and splitting clusters at random accordingly.

Log-likelihood \(\ell_{\mathrm{CV}}(\boldsymbol\lambda)\) is a special case of NCV \citep{wood2026ncv}, in which,
the data omitted from the training fit and the data predicted are set to be
the same, and equivalent to the clusters defined here. Holding out entire clusters
is key to the use of \(\ell_{\mathrm{CV}}(\boldsymbol\lambda)\) for dependent data. Otherise, if dependent
data are split between training and validation sets, the same dependencies in
the training data can exist in the validation data, resulting in the same
undersmoothing of that can happen with REML \citep{opsomer2001, roberts2017, wood2026ncv}. Blocking eliminates this as training data carry
information about validation data only through the smooth structure being
estimated. As \(\ell_{\mathrm{CV}}(\boldsymbol\lambda)\) is based on the independence likelihood for both
training and validation data, no model for dependence is required.

\subsection{Ensuring non-zero likelihoods for validation data}\label{sec-weights}

The usual training fit maximizes the penalized training log-likelihood,
\(\ell_{(-m)}(\boldsymbol\beta) -
\tfrac12\boldsymbol\beta^\top\mathbf S_{\boldsymbol\lambda}\boldsymbol\beta\),
and so ignores validation data. However, both the GEV and GPD have a finite
upper endpoints if \(\xi < 0\). A training fit can
place validation data above such upper endpoints, resulting in
\(\ell_{(m)}(\hat{\boldsymbol\beta}_{\boldsymbol\lambda}^{(-m)}) = -\infty\).
Instead, for given \(\epsilon \ge 0\), let
\(\hat{\boldsymbol\beta}_{\boldsymbol\lambda}^{(-m)}\) maximize
\begin{equation}
\ell^{\epsilon}_{(-m)}(\boldsymbol\beta) =
  \ell_{(-m)}(\boldsymbol\beta) + \epsilon\,\ell_{(m)}(\boldsymbol\beta) -
  \tfrac12\boldsymbol\beta^\top\mathbf S_{\boldsymbol\lambda}\boldsymbol\beta,
\label{eq:wtrain}
\end{equation}
so that validation data are given weight \(\epsilon\) in each training fit,
relative to the unit weight of training data. The case \(\epsilon = 0\)
corresponds to omitting validation data, except that \(\ell^{\epsilon}_{(-m)}(\boldsymbol\beta)\) is
\(-\infty\) unless all data, including validation data, are within the support.

Here is proposed to use a small, positive value for \(\epsilon\). Validation data
then have negligible influence on training fits, as is the aim of cross-validation.
Function \(\ell^{\epsilon}_{(-m)}(\boldsymbol\beta)\) is also expected to be differentiable at each
\(\hat{\boldsymbol\beta}_{\boldsymbol\lambda}^{(-m)}\). As a result \(\ell_{\mathrm{CV}}(\boldsymbol\lambda)\)
is differentiable and its gradient has closed form; for underlying mathematical details see
\citet{wood2016}. The aim is to avoid training fits on that give validation
data on the boundary of an extreme value distribution's support, so that
optimization of \(\boldsymbol\lambda\) can benefit from the gradient of
\(\ell_{\mathrm{CV}}(\boldsymbol\lambda)\) with respect to \(\boldsymbol\lambda\).

--\textgreater{}

The choice of \(\epsilon\) requires a trade-off as small
\(\epsilon\) can give sharp changes in \(\ell_{\mathrm{CV}}(\boldsymbol\lambda)\) as data move towards or away
from the boundary, which make training fits harder to compute, whereas
larger \(\epsilon\) let validation data contribute more to training fits.
Sensitivity to choice of \(\epsilon\) is discussed in Section \ref{sec-sim},
the result of which is ro recommend \(\epsilon = 10^{-2}\), which balanced these
effects well.

\subsection{Optimization for training data}\label{optimization-for-training-data}

By default, each training fit is computed exactly, through inner Newton
iterations started from its previous estimates
(Appendix \ref{app-computation}). \citet{wood2026ncv} instead approximates each
training fit by a single Newton step from the fit to all data, which, when
each of many small neighborhoods is omitted in turn, reduces the cost of
evaluating NCV to about that of a single fit. Its accuracy is assessed in
Section \ref{sec-sim} for folds that comprise single clusters, and for
folds of about \(1/M\) of the data, together with that of two Newton steps.
As the fit to all data includes validation data, its support includes them,
and so a Newton step can be halved until validation data are within
the support. Alternatively, \citet{wood2026ncv} replaces each validation
log-likelihood by its quadratic approximation about the fit to all data,
which is finite for all \(\boldsymbol\beta\). Small validation weights retain
the exact validation log-likelihood, and apply equally to exact and
approximate training fits.

A BFGS quasi-Newton method, as implemented in evgam, is used to maximize
\(\ell_{\mathrm{CV}}(\boldsymbol\lambda)\) for outer iterations. For exact training
fits, its gradient with respect to \(\rho_k\) follows from implicit
differentiation of the score equation of \(\ell^{\epsilon}_{(-m)}(\boldsymbol\beta)\) and, unlike
\(\ell(\boldsymbol\lambda)\), requires only first and second derivatives of the log-likelihood, which are already
calculated during the inner iterations. For approximate training fits, the
gradient is found by finite differences. Details are given in
Appendix \ref{app-cv}.

\section{Uncertainty quantification under dependence}\label{sec-uq}

\subsection{Sandwich covariance matrix}\label{sec-sandwich}

For independent data, uncertainty in
\(\hat{\boldsymbol\beta}_{\boldsymbol\lambda}\) can be quantified through
\(\mathbf V_p = \mathbf H^{-1}\). However, this give unreliable uncertainty
estimates for dependent data because the curvature of the independence
log-likelihood, \(\mathbf H_0\), overstates the information in the data
\citep{chandler2007, varin2011}.

Instead, uncertainty estimates can be based on the sandwich estimator,
\begin{equation}
\mathbf V_s = \mathbf H^{-1}\hat{\mathbf J}\mathbf H^{-1},
\label{eq:sandwich}
\end{equation}
where \(\hat{\mathbf J}\) is an estimate of the variance of the score,
\(\nabla\ell(\boldsymbol\beta)\) \citep{godambe1960, white1982}. Choosing clusters
to be approximately independent mans that \(\mathbf J\) can be estimated
from cluster-based scores. Let \(\nabla\ell_c(\boldsymbol\beta)\) denote the
gradient of \(\ell(\boldsymbol\beta)\) summed over the data in cluster \(c\), and
let
\[
\mathbf u_c = \nabla\ell_c(\hat{\boldsymbol\beta}_{\boldsymbol\lambda}) -
  \frac{1}{C}\mathbf S_{\boldsymbol\lambda}\hat{\boldsymbol\beta}_{\boldsymbol\lambda},
\qquad
\hat{\mathbf J} = \sum_{c=1}^C \mathbf u_c\mathbf u_c^\top,
\]
so that \(\mathbf u_c\) is cluster \(c\)'s contribution to the penalized score,
and the penalty is split across clusters. Inclsuding the penalty term ensures
that \(\sum_c\mathbf u_c = \mathbf 0\). Note that if there are fewer clusters
than coefficients then \(\hat{\mathbf J}\) is rank-deficient with rank
at most \(C - 1\). Also, \(\mathbf V_s\) characterizes the variation of
\(\hat{\boldsymbol\beta}_{\boldsymbol\lambda}\) about
its expectation and therefore does not account for
smoothing bias. By considering independent data, as \(\hat{\mathbf J}\) estimates
\(\mathbf H_0\), then \(\mathbf V_s \approx \mathbf V_f = \mathbf H^{-1}\mathbf H_0\mathbf H^{-1}\),
which is smaller than \(\mathbf V_p\) by
\(\mathbf H^{-1}\mathbf{S}_{\boldsymbol\lambda} \mathbf H^{-1}\). This difference
must be allowed for in uncertainty estimates in order to achieve good coverage
\citep{nychka1988, marra2012}. The balance of these effects for extreme value GAMs is
assessed in Section \ref{sec-sim}.

\subsection{Adjusting for relatively few clusters}\label{adjusting-for-relatively-few-clusters}

Cluster-based sandwich covariance matrices tend to underestimate variance
when there are few clusters, or when some clusters have high leverage
\citep{bell2002}. A jackknife alternative is as follows. For cluster \(c\), let
\(\mathbf H_{0,c} = -\nabla\nabla^\top\ell_c(\boldsymbol\beta)
|_{\boldsymbol\beta = \hat{\boldsymbol\beta}_{\boldsymbol\lambda}}\) be its
contribution to \(\mathbf H_0\), and let
\(\boldsymbol\delta_c = (\mathbf H - \mathbf H_{0,c})^{-1}
\nabla\ell_c(\hat{\boldsymbol\beta}_{\boldsymbol\lambda})\), so that
\(\hat{\boldsymbol\beta}_{\boldsymbol\lambda} - \boldsymbol\delta_c\) is one
Newton step from \(\hat{\boldsymbol\beta}_{\boldsymbol\lambda}\) towards the
estimate with cluster \(c\) removed and \(\boldsymbol\lambda\) fixed. Then let
\begin{equation}
\mathbf V_j = \frac{C - 1}{C}\sum_{c=1}^C
  (\boldsymbol\delta_c - \bar{\boldsymbol\delta})
  (\boldsymbol\delta_c - \bar{\boldsymbol\delta})^\top,
\label{eq:jackknife}
\end{equation}
where \(\bar{\boldsymbol\delta} = C^{-1}\sum_c\boldsymbol\delta_c\), be the
one-step jackknife covariance matrix. Replacing \(\mathbf H\) by
\(\mathbf H - \mathbf H_{0,c}\) inflates each cluster's contribution to
\(\mathbf V_s\) according to its leverage, and for linear regression
\(\mathbf V_j\) is the CR3 covariance matrix of \citet{bell2002}. It requires
only second derivatives of the log-likelihood, and one further Cholesky
decomposition for each cluster. The step \(\boldsymbol\delta_c\) is the
one-step approximation to the change in estimates on omitting data used by
NCV \citep{wood2026ncv}, who notes that jackknife estimates of variance are
too small when omitted data are correlated with retained data, and corrects
for this using cross-validated residuals. Here, as clusters are
approximately independent, no such correlation is present by construction.
A further version evaluates each cluster's score at
\(\hat{\boldsymbol\beta}_{\boldsymbol\lambda} - \boldsymbol\delta_c\), i.e.,
uses cross-validated scores, and is consistent with \(\mathbf V_j\) to first
order. It gave intervals within about 2\% of the width of those from
\(\mathbf V_j\) in simulations, except for distributions with bounded
support, for which \(\hat{\boldsymbol\beta}_{\boldsymbol\lambda} -
\boldsymbol\delta_c\) can place cluster \(c\)'s data close to the boundary of
the support, and this version then gave very wide intervals. It is
therefore not considered further.

\subsection{Smoothing bias}\label{smoothing-bias}

As noted in Section \ref{sec-sandwich}, \(\mathbf V_s\) and \(\mathbf V_j\)
omit \(\mathbf H^{-1}\mathbf{S}_{\boldsymbol\lambda} \mathbf H^{-1}\), and so an
allowance for smoothing bias adds it back, giving, for example,
\begin{equation}
\mathbf V_b = \mathbf V_j +
  \alpha\,\mathbf H^{-1}\mathbf S_{\boldsymbol\lambda}\mathbf H^{-1},
\label{eq:bias}
\end{equation}
for some \(\alpha \ge 1\). As for Bayesian intervals, intervals based on
\(\mathbf V_b\) target coverage averaged across covariate values, rather
than pointwise coverage, and so may still under-cover where the quantity of
interest varies sharply, and over-cover elsewhere. Taking \(\alpha = 1\)
adds the allowance appropriate for independent data. \citet{wood2026ncv} proposes
instead to divide the allowance by a learning rate, which, in the form used
here, gives
\[
\alpha = \max\{\mathrm{tr}(\mathbf V_j)/\mathrm{tr}(\mathbf V_f), 1\},
\]
the ratio of the scale of a covariance matrix that accounts for dependence
to that of one that does not. Under positive dependence \(\alpha > 1\), and
so this inflates the allowance in line with the information lost to
dependence. Both are assessed in Section \ref{sec-sim}, in which \(\alpha\)
was typically between 7 and 12, and are termed the \emph{unscaled} and
\emph{scaled} allowances, respectively.

\subsection{Smoothing parameter uncertainty}\label{smoothing-parameter-uncertainty}

Uncertainty estimates based on \(\mathbf V_s\), \(\mathbf V_j\) or
\(\mathbf V_b\) assume that \(\hat{\boldsymbol\lambda}\) is known. Let
\(\boldsymbol\rho = (\rho_1, \ldots, \rho_K)\) and let \(\mathbf V_\rho\) be a
covariance matrix for \(\hat{\boldsymbol\rho}\). Following \citet{wood2016},
uncertainty in \(\hat{\boldsymbol\rho}\) can be propagated through the
first-order correction
\[
\mathbf V_c = \mathbf V + \mathbf D\mathbf V_\rho\mathbf D^\top,
\qquad
\mathbf D = \partial\hat{\boldsymbol\beta}_{\boldsymbol\lambda}/
            \partial\boldsymbol\rho^\top,
\]
with \(\mathbf V\) given by \(\mathbf V_p\), \(\mathbf V_s\),
\(\mathbf V_j\) or \(\mathbf V_b\), where \(\mathbf D\) follows from implicit
differentiation of \eqref{eq:score}.
For REML, \(\mathbf V_\rho\) is given by \citet{wood2016}. For cross-validation with
exact training fits, \(\hat{\boldsymbol\rho}\) can also be considered an
M-estimator: the gradient of \(\ell_{\mathrm{CV}}(\boldsymbol\lambda)\) is a sum of contributions,
\(\boldsymbol\psi_c\), from each held-out cluster, which gives
\(\mathbf V_\rho \approx \mathbf G^{-1}
(\sum_c\boldsymbol\psi_c\boldsymbol\psi_c^\top)\mathbf G^{-1}\), where
\(\mathbf G\) is the negative Hessian of \(\ell_{\mathrm{CV}}(\boldsymbol\lambda)\) with respect to
\(\boldsymbol\rho\), which is found by differencing that gradient. This
approximation ignores dependence between contributions from clusters held
out together, which share a training fit, requires the optimization of
\(\ell_{\mathrm{CV}}(\boldsymbol\lambda)\) to have converged, and so should be considered only a rough
guide. It is not used for the results of Sections \ref{sec-sim} and
\ref{sec-application}, whose intervals all condition on
\(\hat{\boldsymbol\lambda}\). Where smoothing parameter uncertainty is
important, a cluster bootstrap of the entire procedure is recommended.

\section{Implementation in evgam}\label{sec-software}

Blocked cross-validation and cluster-based covariance matrices are
implemented in evgam \citep{youngman2022} through functions \texttt{cvevgam()} and
\texttt{evgam\_sandwich()}, respectively, and are therefore available for all of
evgam's distributions. Both functions are included from version 1.0.4 of
evgam, which is available from the Comprehensive R Archive Network (CRAN)
\citep{evgam}, and the latest development version is available from GitHub at
\url{https://github.com/byoungman/evgam}. An example call is

\begin{Shaded}
\begin{Highlighting}[]
\NormalTok{fit }\OtherTok{\textless{}{-}} \FunctionTok{cvevgam}\NormalTok{(}\FunctionTok{list}\NormalTok{(prcp }\SpecialCharTok{\textasciitilde{}} \FunctionTok{s}\NormalTok{(x, y) }\SpecialCharTok{+} \FunctionTok{s}\NormalTok{(elev), }\SpecialCharTok{\textasciitilde{}} \FunctionTok{s}\NormalTok{(x, y), }\SpecialCharTok{\textasciitilde{}} \DecValTok{1}\NormalTok{),}
               \AttributeTok{data =}\NormalTok{ prcp\_df, }\AttributeTok{family =} \StringTok{"gev2"}\NormalTok{,}
               \AttributeTok{folds =} \DecValTok{5}\NormalTok{, }\AttributeTok{group =} \StringTok{"year"}\NormalTok{, }\AttributeTok{seed =} \DecValTok{1}\NormalTok{, }\AttributeTok{rho0.offset =} \DecValTok{2}\NormalTok{)}
\NormalTok{fit\_jk }\OtherTok{\textless{}{-}} \FunctionTok{evgam\_sandwich}\NormalTok{(fit, }\AttributeTok{id =} \StringTok{"year"}\NormalTok{, }\AttributeTok{type =} \StringTok{"jackknife"}\NormalTok{,}
                         \AttributeTok{bias =} \StringTok{"scaled"}\NormalTok{)}
\end{Highlighting}
\end{Shaded}

which gives five-fold blocked cross-validation with folds of entire years,
small validation weights, \(\epsilon = 10^{-2}\), which are the default for
families \texttt{"gev2"} and \texttt{"gpd2"}, and then \(\mathbf V_b\) with the scaled
allowance. By default, \(\boldsymbol\rho\) starts from its REML estimates
plus \texttt{rho0.offset}, which is zero by default. Positive values, such as
\texttt{rho0.offset\ =\ 2} used in Sections \ref{sec-sim} and
\ref{sec-application}, start from smoother fits, which, for distributions
with bounded support, makes training fits less likely to exclude
validation data at the start. Both functions return objects of class
\texttt{evgam}, and so \texttt{predict()}, \texttt{simulate()}, \texttt{plot()} and \texttt{summary()} can be
used as usual. Further arguments, e.g., for other folds and for
approximate training fits, and the use of mgcv for NCV, are described in
Appendix \ref{supp-software}.

\section{Simulation studies}\label{sec-sim}

\subsection{Design}\label{design}

These studies mimic the application of Section \ref{sec-application}, in
which return levels are estimated from annual maxima at a network of
dependent locations; studies of threshold excesses are given in
Appendix \ref{supp-gpd}. Each study comprises 100 simulations, each of
which comprises the following steps.

\begin{enumerate}
\def\labelenumi{\arabic{enumi}.}
\tightlist
\item
  Draw \(J = 200\) locations, \(x_1 < \cdots < x_J\), uniformly on \([0, 1]\).
\item
  Let \(W(x)\) be a Gaussian process with zero mean, unit variance and
  correlation function \(\exp\{-(|x - x'|/\phi_1)^{\delta_1}\}\), where
  \(\phi_1 = 0.2\) and \(\delta_1 \approx 2\), and let
  \(\psi(x) = \psi_0\exp\{0.25W(x)\}\), which varies smoothly with \(x\), with
  a few peaks and troughs on \([0, 1]\).
\item
  For each of 50 independent years, which form \(C = 50\) clusters, simulate
  \(Y(x_1), \ldots, Y(x_J)\) from a Gaussian copula with correlation
  function \(\exp(-|x - x'|/\phi_2)\), where \(\phi_2 = 0.045\), and margins
  \(\Pr\{Y(x) \le y\} = F_{\mathrm{GPD}}(y; \psi(x), \xi)^{365}\), i.e., the
  maximum of 365 independent daily values, which is very close to
  \(GEV(\mu(x), \sigma(x), \xi)\).
\item
  Fit \(Y(x) \sim GEV(\mu(x), \sigma(x), \xi)\), with \(\mu(x) = g_\mu(x)\),
  \(\log\sigma(x) = g_\sigma(x)\) and \(\xi\) constant, where \(g_\mu\) and
  \(g_\sigma\) are cubic regression splines of rank 30, with smoothing
  parameters estimated by each approach below. If REML fails, return to
  step 1.
\item
  For each fit and covariance matrix \(\mathbf V\), estimate \(z_p(x_j)\),
  which satisfies \(\Pr\{Y(x_j) \le z_p(x_j)\} = 1 - p\), with \(p = 0.01\),
  and give a 95\% confidence interval by the 2.5\% and 97.5\% quantiles of
  \(z_p(x_j)\) for 5000 samples from
  \(N(\hat{\boldsymbol\beta}_{\boldsymbol\lambda}, \mathbf V)\), which
  conditions on \(\hat{\boldsymbol\lambda}\).
\end{enumerate}

For the GEV distribution, shapre parameters \(\xi = 0.15\), and \(\xi = -0.4\)
are used, for which annual maxima have an unbounded and bounded upper tail,
respectively. Constant \(\psi_0\) is chosen so that the GEV location parameter is
about 33.5 on average, e.g., \(\psi_0 = 3.53\) for \(\xi = 0.15\). Smoothing
parameters are estimated by

\begin{itemize}
\tightlist
\item
  REML;
\item
  blocked cross-validation, with years as clusters, whose versions differ
  in their folds: five groups of ten years assigned at random
  (``five-fold''), single years (``leave-one-year-out''), or ten random splits
  of years with ratio 4:1 (``random splits''); in their training fits: exact,
  or approximated by one or two Newton steps or by the quadratic
  approximation of \citet{wood2026ncv}; and in their treatment of validation data:
  omitted, or given weight \(\epsilon = 0\), \(10^{-4}\), \(10^{-3}\) or
  \(10^{-2}\) (Section \ref{sec-weights}), with \(\epsilon = 10^{-2}\) unless
  stated otherwise. Each starts from REML estimates of
  \(\boldsymbol\rho\) plus 2, i.e., \texttt{rho0.offset\ =\ 2}
  (Section \ref{sec-software});
\item
  NCV, using \texttt{gam()} of the R package mgcv (version 1.9-5) with family
  \texttt{gevlss}, the same model and neighborhoods comprising entire years,
  and, for \(\xi = -0.4\), also QNCV, through \texttt{method\ =\ "QNCV"}.
\end{itemize}

Uncertainty is quantified through \(\mathbf V_p\), \(\mathbf V_s\),
\(\mathbf V_j\) and \(\mathbf V_b\) with the unscaled and scaled
allowances, with years as clusters, and, for NCV, through the covariance
matrix of \citet{wood2026ncv}. To separate NCV's smoothing parameter estimates
from its covariance matrix, evgam is also fitted with smoothing parameters
fixed at those of NCV. Accuracy is summarized by root mean squared error
(RMSE), \(\{J^{-1}\sum_j[\hat z_p(x_j) - z_p(x_j)]^2\}^{1/2}\), and two
approaches by the geometric mean over simulations of the ratio of their
RMSEs, termed the \emph{paired RMSE ratio}. Coverage of 95\% confidence
intervals is averaged over locations and then over simulations. Monte Carlo
uncertainty is quantified through the variability of each summary over
simulations.

\subsection{Annual maxima with unbounded upper tail}\label{annual-maxima-with-unbounded-upper-tail}

\begin{figure}

{\centering \includegraphics[width=\textwidth,height=0.85\textheight,keepaspectratio]{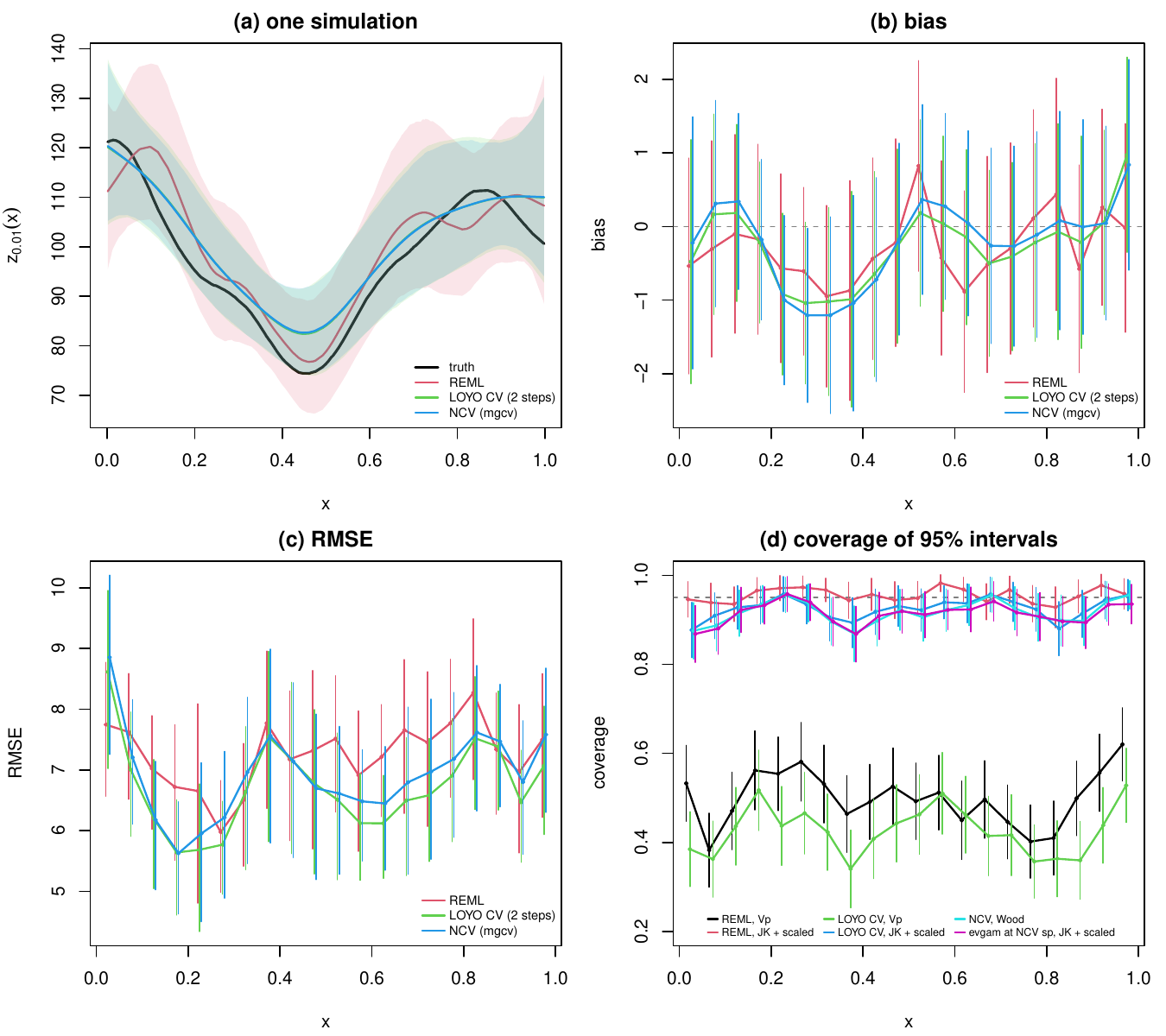} 

}

\caption{Simulation study of annual maxima, $\xi = 0.15$: (a) true $z_{0.01}(x)$ for a single simulation with its estimates and 95\% confidence intervals from REML and leave-one-year-out cross-validation with two Newton steps (LOYO CV), both based on $\mathbf V_b$ with the scaled allowance, and from NCV, based on the covariance matrix of \citet{wood2026ncv}; (b) bias and (c) RMSE of estimates of $z_{0.01}(x)$ against $x$, in bins of width 0.05; and (d) coverage probability of 95\% confidence intervals against $x$, for each approach, where JK denotes $\mathbf V_b$ with the scaled allowance, and Wood the covariance matrix of \citet{wood2026ncv}. Vertical bars give approximate 95\% Monte Carlo intervals.}\label{fig:sim-gev}
\end{figure}

\begin{table}[ht]
\centering
\caption{Simulation study of annual maxima, $\xi = 0.15$: paired RMSE ratio of $z_{0.01}(x)$ estimates relative to REML, with 95\% Monte Carlo intervals; coverage probability of 95\% confidence intervals based on $\mathbf V_p$, $\mathbf V_j$ and $\mathbf V_b$ with unscaled and scaled allowances; and mean time per fit. $^\dagger$For NCV, coverage is based on the covariance matrix of \citet{wood2026ncv}. Monte Carlo standard errors of coverage probabilities are about 0.01.}
\label{tab:gev-main}
\small
\begin{tabular}{llccccr}
\hline
Smoothing parameters & RMSE ratio & $\mathbf V_p$ & $\mathbf V_j$ & Unscaled & Scaled & Time (s) \\
\hline
REML & 1 & 0.49 & 0.93 & 0.93 & 0.95 & 2 \\
Leave-one-year-out, two steps & 0.906 (0.881, 0.931) & 0.42 & 0.90 & 0.90 & 0.92 & 43 \\
Leave-one-year-out, quadratic & 0.906 (0.881, 0.933) & 0.41 & -- & 0.90 & 0.92 & 14 \\
Five-fold, exact & 0.911 (0.888, 0.935) & 0.42 & -- & 0.90 & 0.92 & 11 \\
NCV & 0.912 (0.881, 0.945) & -- & -- & -- & 0.92$^\dagger$ & 61 \\
evgam at NCV's $\hat{\boldsymbol\lambda}$ & 0.912 (0.881, 0.945) & 0.41 & -- & 0.89 & 0.91 & -- \\
\hline
\end{tabular}
\end{table}

Blocked cross-validation smoothed more than REML, and was more accurate. In
the median, log smoothing parameters from leave-one-year-out
cross-validation exceeded those of REML by 2.7 for \(g_\mu\) and 3.5 for
\(g_\sigma\), which about halved the effective degrees of freedom, and every
version reduced the RMSE of REML by about 9\%, as did NCV
(Table \ref{tab:gev-main}). The additional smoothing flattens peaks
(Figure \ref{fig:sim-gev}b): for the highest 10\% of \(z_{0.01}(x)\) in each
simulation, bias was \(-3.1\) for leave-one-year-out cross-validation and
\(-3.6\) for NCV, against \(-0.5\) for REML.

The versions of blocked cross-validation differed little
(Appendix \ref{supp-variants}). Two Newton steps reproduce exact
leave-one-year-out cross-validation in about half the time, and one step
and the quadratic approximation changed estimates of \(z_{0.01}(x)\) by less
than 1\%. As the support did not constrain training fits, the treatment of
validation data made no difference. Splines of rank 50 changed RMSEs by at
most 0.3\%.

Coverage was determined mainly by the covariance matrix. Intervals based on
\(\mathbf V_p\), which ignores dependence within years, had coverage below
0.5 (Table \ref{tab:gev-main}). \(\mathbf V_j\) increased this to 0.93 for REML
and 0.90 for leave-one-year-out cross-validation, and \(\mathbf V_b\) with
the scaled allowance to 0.95 and 0.92, whereas the unscaled allowance
added little. The covariance matrix of NCV gave similar coverage. For
cross-validation, the shortfall is due to bias at peaks, where coverage was
0.89, rather than to narrow intervals, as the median interval width was
about \(3.92 \times\)RMSE. Cross-validation therefore gave more accurate
point estimates, and REML better-calibrated intervals.

\subsection{Annual maxima with bound upper tail}\label{annual-maxima-with-bound-upper-tail}

\begin{table}[ht]
\centering
\caption{Simulation study of annual maxima with $\xi = -0.4$: for five-fold cross-validation with each treatment of validation data, and leave-one-year-out cross-validation with approximate training fits, the percentage of simulations for which the criterion was not finite at its starting values (Fail) or its optimization converged (Converged), the paired RMSE ratio of $z_{0.01}(x)$ estimates relative to REML, with 95\% Monte Carlo intervals, and the coverage probability of 95\% confidence intervals based on $\mathbf V_b$ with the scaled allowance, over all locations (All) and over the 10\% of locations with the highest $z_{0.01}(x)$ in each simulation (Top 10\%). For REML, coverage is 0.93 and 0.92. $^\dagger$NCV of \citet{wood2026ncv}, using mgcv, leaving out one year at a time; Fail gives the percentage of simulations for which \texttt{gam()} gave no estimates as its criterion was not finite. $^\ddagger$Coverage is based on the covariance matrix of \citet{wood2026ncv}.}
\label{tab:bounded}
\small
\begin{tabular}{lrrlcc}
\hline
 & & & & \multicolumn{2}{c}{Coverage} \\
Approach & Fail & Converged & RMSE ratio & All & Top 10\% \\
\hline
Validation data omitted & 98 & -- & -- & -- & -- \\
$\epsilon = 0$ & 1 & 3 & 0.981 (0.938, 1.026) & 0.93 & 0.88 \\
$\epsilon = 10^{-4}$ & 0 & 100 & 0.939 (0.912, 0.966) & 0.94 & 0.89 \\
$\epsilon = 10^{-3}$ & 0 & 99 & 0.937 (0.910, 0.965) & 0.94 & 0.89 \\
$\epsilon = 10^{-2}$ & 0 & 100 & 0.928 (0.903, 0.955) & 0.94 & 0.89 \\
Leave-one-year-out, one step & 0 & 47 & 0.927 (0.905, 0.948) & 0.94 & 0.90 \\
Leave-one-year-out, quadratic & 0 & 99 & 0.966 (0.938, 0.995) & 0.93 & 0.86 \\
NCV$^\dagger$ & 98 & 1 & -- & -- & -- \\
QNCV$^\dagger$ & 0 & 11 & 1.854 (1.483, 2.318) & 0.79$^\ddagger$ & -- \\
\hline
\end{tabular}
\end{table}

Where the support constrained training fits, small validation weights
were needed. With \(\xi = -0.4\), the largest data were close to the upper
endpoint: for the REML fit, the smallest value of
\(1 + \xi\{y - \mu(x)\}/\sigma(x)\), which is zero at the endpoint, was 0.026
in the median simulation. Omitting validation data then gave a criterion
that was not finite for 98\% of simulations (Table \ref{tab:bounded}).
With \(\epsilon = 0\), training fits were on the boundary of the support,
where the gradient of \(\ell^{\epsilon}_{(-m)}(\boldsymbol\beta)\) was about
200 rather than zero, and so the optimization converged for only 3\% of
simulations, and estimates were about 6\% less accurate than with
\(\epsilon = 10^{-2}\), for which it always converged, in 23 seconds per fit,
against 4 seconds for REML. Smaller \(\epsilon\) also always converged but,
as anticipated in Section \ref{sec-weights}, its training fits were harder
to compute: at the selected smoothing parameters, some had not converged to
the tolerance used for inner iterations in 74\% and 91\% of simulations for
\(\epsilon = 10^{-3}\) and \(10^{-4}\), against 50\% for \(10^{-2}\), and
estimates were about 1\% less accurate.

Approximate training fits were less reliable or less accurate. With one
Newton step, step halving makes the criterion change sharply with
\(\boldsymbol\rho\), and the optimization converged for only 47\% of
simulations. The quadratic approximation of \citet{wood2026ncv}, as implemented
in evgam, converged for 99\%, but was about 4\% less accurate than
\(\epsilon = 10^{-2}\), as it replaces, rather than approximates, the
validation log-likelihood where the support constrains training fits.

NCV and QNCV implemented in mgcv performed poorly where the support constrained
training fits. NCV gave no estimates for 98 of 100 simulations, because its
estimates put validatoin data outside of the fitted distribution's support,
resulting in and undefined log-likelihood. QNCV always gave a finite
criterion, even though exact training fits at its smoothing parameters put
validation data outside the support for 95\% of simulations, but its
optimization converged for only 11\%, and its RMSE was almost twice that of
REML. The quadratic approximation as implemented in evgam has the same criterion
but converged for 99\% of simulations and was far more accurate, and so the
difference lies in their computation, probably mainly the optimization of QNCV.

Coverage with the scaled allowance was close to 0.95 for all approaches
other than QNCV, but again lowest at peaks: for the highest 10\% of
\(z_{0.01}(x)\), it was 0.89 with \(\epsilon = 10^{-2}\), against 0.92 for
REML. Simulations of threshold excesses (Appendix \ref{supp-gpd}) gave the
same findings about validation weights.

\section{Application: Colorado annual maximum precipitation}\label{sec-application}

The approach is now used to estimate return levels for annual maximum daily
precipitation over Colorado, US, from the NA-CORDEX ensemble of regional
climate model simulations \citep{mearns2017}. Annual maxima are of daily
precipitation simulated by WRF driven by GFDL-ESM2M for the historical period,
on a regular grid of spacing 0.22\(^\circ\), and are available in R package
evgmrf \citep{evgmrf} as dataset \texttt{COorder}. They comprise 56 years of annual maxima (1950-2005) for 448 grid
cells, which is a 28 by 16 longitude/latitude grid covering Colorado, and
gives 25088 annual maxima. Annual maxima at nearby
grid cells in a given year are often caused by the same storms, and are
strongly dependent: Spearman's correlation between annual maxima at
adjacent grid cells averages 0.76, and at grid cells
four apart 0.3, and it is still
0.11 at grid cells ten apart. Different years are,
however, approximately independent, and so years are treated as
independent clusters, and grid cells within years as dependent, i.e.,
\(C = 56\).

Assume that \(Y(\boldsymbol x) \sim GEV(\mu(\boldsymbol x),
\psi(\boldsymbol x), \xi)\), where \(\boldsymbol x\) comprises longitude, \(x\),
latitude, \(y\), and standardized elevation, \(e\), with
\(\mu(\boldsymbol x) = g_{\mu,1}(x, y) + g_{\mu,2}(e)\),
\(\log\psi(\boldsymbol x) = g_\psi(x, y)\) and \(\xi\) constant, where
\(g_{\mu,1}\) and \(g_\psi\) are thin plate regression splines of rank 30, and
\(g_{\mu,2}\) is a thin plate regression spline of rank 10. The GEV is parametrized
so that \(-1 < \xi < 0.5\).
Smoothing parameters are estimated by REML and by blocked
cross-validation with five folds of entire years, with small validation
weights, \(\epsilon = 10^{-2}\). REML is used as it would be if dependence
were ignored, i.e., with uncertainty quantified through \(\mathbf V_p\).
For blocked cross-validation, uncertainty is quantified through
\(\mathbf V_b\) with the scaled allowance, i.e., the jackknife covariance
matrix \(\mathbf V_j\) with the scaled allowance for smoothing bias.
Intervals condition on \(\hat{\boldsymbol\lambda}\).

\begin{figure}

{\centering \includegraphics[width=\textwidth,height=0.7\textheight,keepaspectratio]{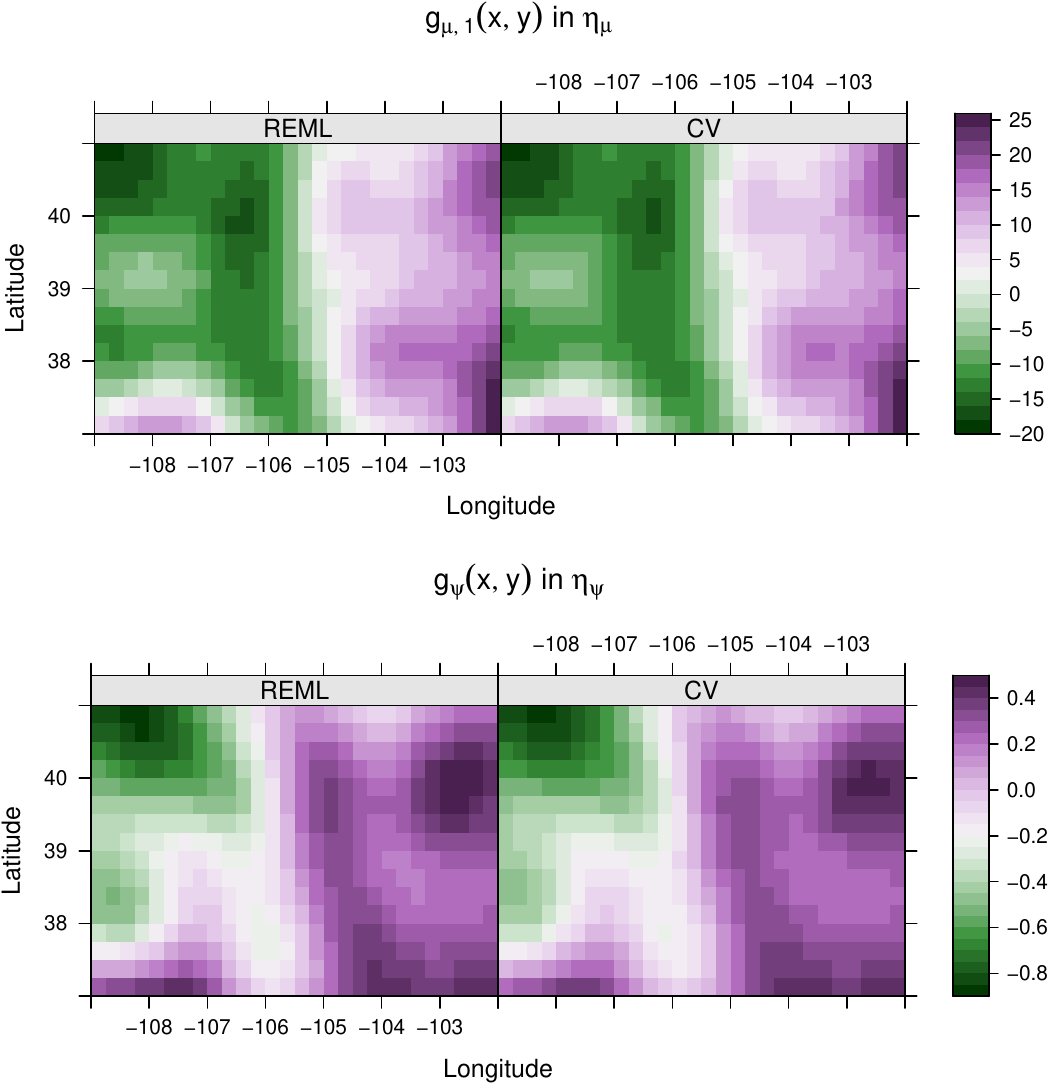} 

}

\caption{Estimated spatial smooths, $g_{\mu,1}(x, y)$ in $\eta_\mu$ (top) and $g_\psi(x, y)$ in $\eta_\psi$ (bottom), from REML (left) and blocked cross-validation (right), each centered to have mean zero over the grid. Each row shares a color scale.}\label{fig:app-smooths}
\end{figure}

\begin{figure}

{\centering \includegraphics[width=0.6\linewidth]{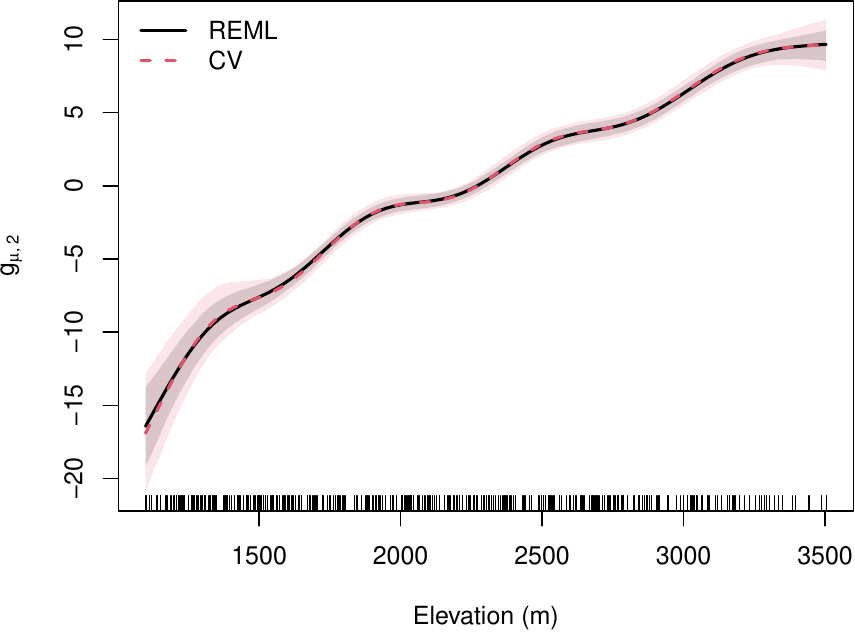} 

}

\caption{Estimated elevation effect, $g_{\mu,2}$, in $\eta_\mu$, from REML (solid) and blocked cross-validation (dashed), with pointwise 95\% confidence intervals based on $\mathbf V_p$ for REML and on the jackknife covariance matrix with the scaled allowance for smoothing bias for blocked cross-validation. Each curve is centered to have mean zero over the range of elevation shown. Ticks show grid cells' elevations.}\label{fig:app-elev}
\end{figure}

Figures \ref{fig:app-smooths} and \ref{fig:app-elev} show the estimated
spatial smooths and elevation effect from the two fits. No meaningful difference
is evident between the estimated smooths, but a clear increase in uncerainty
estimates can be seen in the trend with elevation.

The model has 70 coefficients and there are 56 clusters,
and so \(\hat{\mathbf J}\), and hence \(\mathbf V_s\) and \(\mathbf V_j\), have
rank at most 55. The cross-validated fit has
65.6 effective degrees of freedom, and so in some
directions in which it varies, \(\mathbf V_s\) and \(\mathbf V_j\) give no
variance. The allowance for smoothing bias in \(\mathbf V_b\) adds variance
in every penalized direction, so that \(\mathbf V_b\) has rank
70, but in those directions it is the only source of variance,
and so standard errors of quantities that depend strongly on them may be
too small. Fewer effective degrees of freedom than clusters, e.g., through
a smaller basis, or more clusters, would avoid this.

\begin{figure}

{\centering \includegraphics[width=\textwidth,height=0.7\textheight,keepaspectratio]{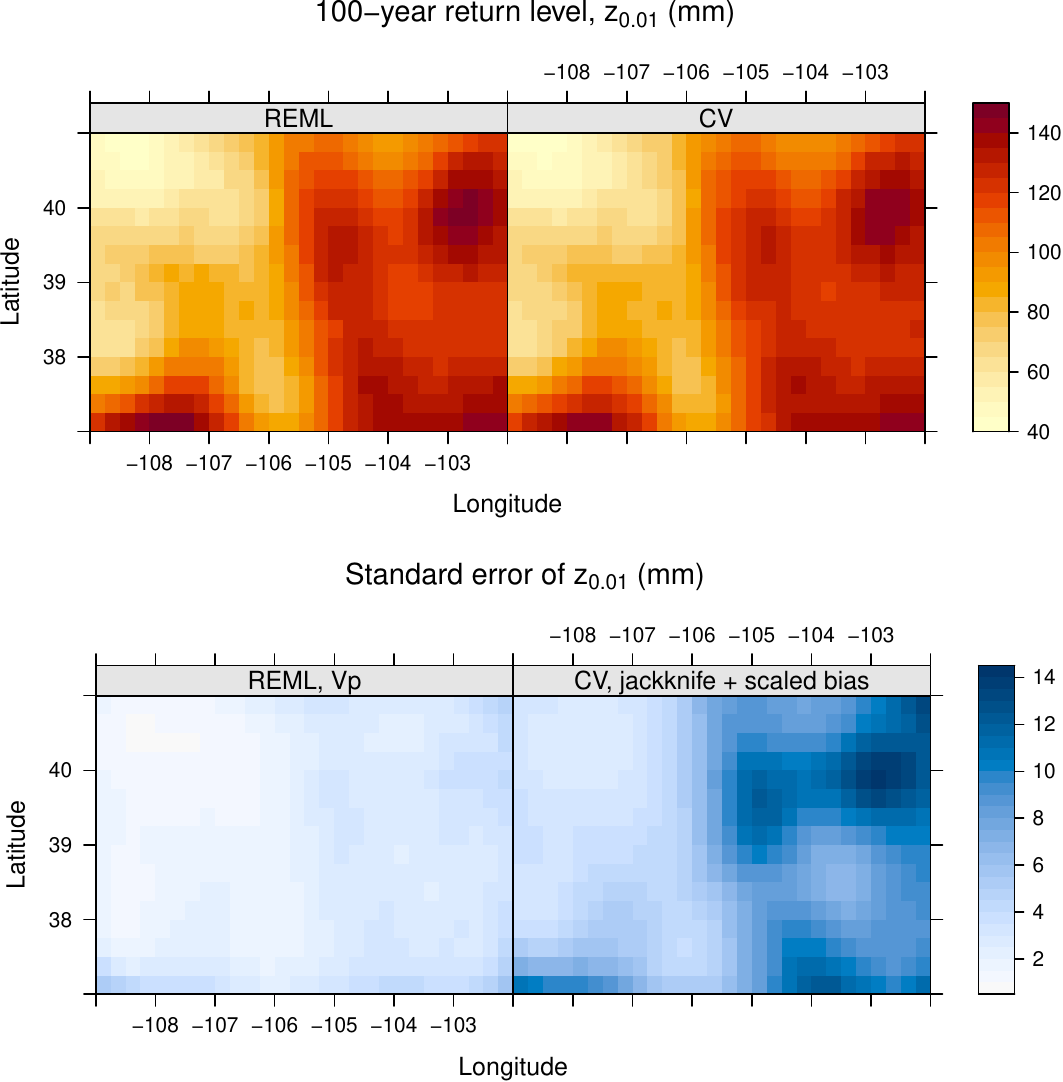} 

}

\caption{Maps of 100-year return level estimates, $z_{0.01}$ (mm; top), from REML (left) and blocked cross-validation (right), and of their standard errors (mm; bottom), based on $\mathbf V_p$ for REML and on the jackknife covariance matrix with the scaled allowance for smoothing bias for blocked cross-validation. Each row shares a color scale.}\label{fig:app-maps}
\end{figure}

Figure \ref{fig:app-maps} maps 100-year return level estimates,
i.e., \(z_p\) for \(p = 0.01\) \citep[Section 2.2]{youngman2022}, from REML and
blocked cross-validation, together with their standard errors, the
latter of which account for dependence between grid cells within years.
Return level estimates from blocked
cross-validation differ from those from REML by between
-4.6\% and 3.8\%.
For blocked cross-validation, the median ratio of standard errors based on
\(\mathbf V_s\) to those based on \(\mathbf V_p\) is
2.9; \(\mathbf V_j\) increases standard
errors by a further factor of 1.02, and the scaled
allowance of \(\mathbf V_b\) by 0.984. Overall,
standard errors from blocked cross-validation are
2.8 times those from REML in the median, which
indicates how much REML, used as if data were independent, understates
uncertainty. Although return level estimates look very similar,
standard errors from blocked cross-validation are up to seven times greater
than those of REML, where return level estimates are largest.

\section{Summary}\label{sec-discussion}

Blocked cross-validation, the special case of neighborhood
cross-validation \citep{wood2026ncv} in which folds comprise entire,
approximately independent clusters, offers a relatively simple approach to
estimating smoothing parameters of GAM forms for extreme value distribution
parameters when data are dependent. Its main novelty is to give validation
data a small weight, \(\epsilon\), in each training fit, which ensures that
they are within the support of each training fit, so that the criterion is finite
and smooth, and its gradient is valid. Coupled with cluster-based
covariance matrices, neither estimation nor uncertainty quantification
requires a model for dependence, only a choice of clusters.

In simulations of annual maxima at dependent locations, blocked
cross-validation smoothed more than REML and reduced the RMSE of 100-year
return level estimates by 7\% to 9\%, as did NCV where the support did not
constrain training fits. Where it did, omitting validation data, and NCV as
implemented in mgcv, gave a criterion that was not finite for 98\% of data
sets, \(\epsilon = 0\) rarely converged, and QNCV rarely converged and had
almost twice the RMSE of REML, whereas \(\epsilon = 10^{-2}\) converged for
every data set and was as accurate as any alternative. Newton-step
approximations to training fits were accurate only where the support did
not constrain them, and the quadratic approximation, as implemented in
evgam, converged reliably but was then less accurate. Intervals based on
\(\mathbf V_p\) had coverage below 0.5, whereas \(\mathbf V_b\) with the scaled
allowance gave 0.92 to 0.95, with the shortfall due to bias at peaks
rather than to intervals that were too narrow. Simulations of threshold excesses
gave the same findings.

The approach has some drawbacks. Each evaluation of
\(\ell_{\mathrm{CV}}(\boldsymbol\lambda)\) requires \(M\) training fits, each to
all data, although warm starts limit this cost. Estimates depend on the
assignment of clusters to folds, and clusters must be sufficiently long, or
separated, to be approximately independent, yet sufficiently numerous for
both cross-validation and \(\hat{\mathbf J}\) to be stable. The additional
smoothing increases smoothing bias, which \(\mathbf V_b\) allows for only
averaged across covariate values, and so smoothing parameter estimates from
cross-validation, and intervals from REML with \(\mathbf V_b\), may be
preferred for point estimates and for intervals, respectively. Intervals
here also condition on \(\hat{\boldsymbol\lambda}\).

Small validation weights apply to any distribution whose log-likelihood
tends to \(-\infty\) at the boundary of its support, to other forms of
cross-validation, such as NCV with small neighborhoods, and to penalized
likelihood models outside extreme value analysis. Other proper scoring
rules, such as threshold-weighted scores \citep{gneiting2007}, could better
target upper tails, and a cluster bootstrap of the entire procedure would
better quantify smoothing parameter uncertainty.

\section*{Software and code}\label{software-and-code}
\addcontentsline{toc}{section}{Software and code}

Functions \texttt{cvevgam()} and \texttt{evgam\_sandwich()} are available in version
1.0.4 of the R package evgam, available from CRAN \citep{evgam}, and its latest
version at \url{https://github.com/byoungman/evgam}. R scripts to reproduce the
simulation studies of Section \ref{sec-sim} and the application of
Section \ref{sec-application} are available from the author.

\section*{Acknowledgements}\label{acknowledgements}
\addcontentsline{toc}{section}{Acknowledgements}

The author is grateful to Ioannis Papastathopoulos, Phil Sansom, Sophia
Groninger, Patrik Bohlinger, Theo Economou, Simon Brown, Emma Simpson, Haya
Kamel and Paul Northrop for conversations that motivated this work. No
funding was obtained for this work.

\section*{Disclosure statement}\label{disclosure-statement}
\addcontentsline{toc}{section}{Disclosure statement}

The author reports there are no competing interests to declare.

\section*{Declaration of generative AI use}\label{declaration-of-generative-ai-use}
\addcontentsline{toc}{section}{Declaration of generative AI use}

Generative AI (Claude Sonnet 4.6, 5 and 5.5, Anthropic) was used to assist with drafting and
checking some R code, and with formulating some skeleton manuscript text and
proof-reading. The author reviewed all such output and takes full
responsibility for the content.

\section*{Data availability statement}\label{data-availability-statement}
\addcontentsline{toc}{section}{Data availability statement}

The annual maxima used in Section \ref{sec-application} are from the
NA-CORDEX ensemble \citep{mearns2017} and are available as dataset \texttt{COorder} in
the R package evgmrf \citep{evgmrf}, available from CRAN.

\appendix

\section{Computational details of blocked cross-validation}\label{app-cv}

\subsection{Computational considerations}\label{app-computation}

Log-likelihood \(\ell_{\mathrm{CV}}(\boldsymbol\lambda)\) is maximized using the BFGS quasi-Newton method that
evgam uses for outer iterations. Three considerations improve efficiency.
First, each fold's basis functions, penalty matrices and design matrices
are created once, so that evaluating \(\ell_{\mathrm{CV}}(\boldsymbol\lambda)\) only requires re-running
each fold's inner iterations. Secondly, each fold's inner iterations for a
new \(\boldsymbol\lambda\) start from its coefficient estimates for the last
accepted \(\boldsymbol\lambda\); as
\(\hat{\boldsymbol\beta}_{\boldsymbol\lambda}^{(-m)}\) varies smoothly with
\(\boldsymbol\lambda\), few Newton steps are then typically needed. Thirdly,
the gradient of \(\ell_{\mathrm{CV}}(\boldsymbol\lambda)\) is only needed for accepted steps, for which fold
coefficient estimates are already available, and not for every evaluation
of \(\ell_{\mathrm{CV}}(\boldsymbol\lambda)\) during line searches.

As the gradient of \(\ell_{\mathrm{CV}}(\boldsymbol\lambda)\) assumes that each training fit is a stationary point,
inner iterations are judged to have converged only if the largest absolute
gradient of \(\ell^{\epsilon}_{(-m)}(\boldsymbol\beta)\) is below a tolerance, which by default is
smaller than that used for REML. A training fit that has not converged is
continued from its estimates, and then started again from the average of
other folds' estimates and from evgam's initial values, keeping whichever
attains the largest value of \(\ell^{\epsilon}_{(-m)}(\boldsymbol\beta)\). If the BFGS update fails to
give a direction of ascent, it is skipped, or the approximation to the
inverse Hessian is reset, rather than the outer iterations stopping, and,
if they stop with gradient above a tolerance, they are restarted from where
they stopped.

Once \(\hat{\boldsymbol\lambda}\) has been found, the model is refitted to
all data. As each training set comprises a proportion \((M - 1)/M\) of the
data, \(\hat{\boldsymbol\lambda}\) could be rescaled before this final fit.
Asymptotically, the optimal \(\lambda_k\) in \(\ell(\boldsymbol\beta, \boldsymbol\lambda)\) grows like
\(n^{1/(2s+1)}\) for penalties on derivatives of order \(s\), which suggests
multiplying by \(\{M/(M-1)\}^{1/(2s+1)}\). This is approximately 1.05 for
\(M = 5\) and \(s = 2\), and so is negligible compared with the sampling
variability of \(\hat{\boldsymbol\rho}\); multiplying by \(M/(M-1)\), which
holds \(\lambda_k/n\) fixed, would over-correct. No rescaling is used by
default.

For training fits approximated by Newton steps, let
\(\hat{\boldsymbol\beta}_{\boldsymbol\lambda}\) maximize \(\ell(\boldsymbol\beta, \boldsymbol\lambda)\).
A first step is \(\hat{\boldsymbol\beta}_{\boldsymbol\lambda} -
\mathbf H_{(-m)}^{-1}\mathbf g_{(-m)}\), where \(\mathbf g_{(-m)}\) is the
gradient of the penalized training log-likelihood at
\(\hat{\boldsymbol\beta}_{\boldsymbol\lambda}\), and \(\mathbf H_{(-m)}\) is
its negative Hessian there, and further steps are taken from the result.
Each step is halved until all data are within the support and the training
objective does not decrease, beyond rounding error, and steps stop once
the gradient is below the tolerance used for inner iterations. The
gradient of \(\ell_{\mathrm{CV}}(\boldsymbol\lambda)\) is then found by central differences.

\subsection{Distributions with bounded support}\label{app-bounded}

The GPD has a finite upper endpoint if \(\xi < 0\), and the GEV distribution
has a finite upper endpoint if \(\xi < 0\) and a finite lower endpoint if
\(\xi > 0\). If a held-out observation lies outside the support of a training
fit, then that observation has zero likelihood and
\(\ell_{\mathrm{CV}}(\boldsymbol\lambda) = -\infty\). Starting from smoother
fits, such as from REML estimates of \(\boldsymbol\rho\) plus a constant,
reduces the chance of this, but, in the simulations of
Section \ref{sec-sim} with \(\xi = -0.4\), did not avoid it.

Small validation weights avoid it as follows. Consider the GPD, for which
\(\log f_{\mathrm{GPD}}(y; \psi, \xi) = -\log\psi - (1 + 1/\xi)\log z\),
where \(z = 1 + \xi y/\psi\), and suppose that \(-1 < \xi < 0\), so that
\(1 + 1/\xi < 0\) and \(\log f_{\mathrm{GPD}} \to -\infty\) as \(z \to 0\), i.e.,
as \(y\) approaches the upper endpoint. Suppose that, without validation
data, the training fit would place validation datum \(y_i\) outside the
support, so that, in \(\ell^{\epsilon}_{(-m)}(\boldsymbol\beta)\), the gradient of the training
log-likelihood pushes \(z_i\) towards zero, with magnitude, \(g\) say, that
does not depend on \(\epsilon\). The validation datum's contribution to the
gradient of \(\ell^{\epsilon}_{(-m)}(\boldsymbol\beta)\) pushes \(z_i\) away from zero, with magnitude
approximately \(\epsilon\,|1 + 1/\xi|/z_i\). At the training fit these
balance, which gives
\[
z_i \approx \epsilon\,|1 + 1/\xi|/g,
\]
i.e., \(z_i\) is approximately proportional to \(\epsilon\). The validation
datum's contribution to \(\ell_{\mathrm{CV}}(\boldsymbol\lambda)\) is then approximately
\(-\log\psi - (1 + 1/\xi)\log z_i \approx |1 + 1/\xi|\log\epsilon +
\text{constant}\), and so is bounded below, and the curvature of
\(\epsilon\log f_{\mathrm{GPD}}\) in \(z_i\) is
\(\epsilon\,|1 + 1/\xi|/z_i^2\), which grows like \(1/\epsilon\). The GEV
distribution's upper endpoint behaves in the same way. Its lower endpoint
for \(\xi > 0\) behaves differently, as then
\(\log f_{\mathrm{GEV}}\) includes \(-z^{-1/\xi}\), which tends to \(-\infty\)
faster, but again ensures that validation data are within the support.

Small validation weights therefore cap, in effect, the loss of each
validation datum that a training fit would exclude, while leaving the
loss of other validation data unchanged. \citet{wood2026ncv} instead replaces the
loss of every validation datum by its quadratic approximation about the
fit to all data, which is finite for all \(\boldsymbol\beta\). A proper
scoring rule that remains finite outside the support, such as the
continuous ranked probability score \citep{gneiting2007}, could also be used,
although its gradient would no longer take a simple form.

\section{Further details of the implementation in evgam}\label{supp-software}

This section gives further details of functions \texttt{cvevgam()} and
\texttt{evgam\_sandwich()} of the R package evgam, whose use is illustrated in
Section \ref{sec-software}. Arguments of \texttt{cvevgam()} that control cross-validation are as follows.

\begin{itemize}
\tightlist
\item
  \texttt{group}: the variable that defines clusters, e.g., \texttt{group\ =\ "year"}, so
  that folds comprise entire clusters.
\item
  \texttt{folds}: the number of folds, e.g., \texttt{folds\ =\ 5} for five-fold
  cross-validation; \texttt{folds} equal to the number of clusters gives
  leave-one-cluster-out cross-validation.
\item
  \texttt{ratio}: a ratio of training to validation data, which gives repeated
  random splits of clusters instead of folds.
\item
  \texttt{holdout} and \texttt{holdout.weight}: \texttt{holdout\ =\ "weights"} gives validation
  data weight \texttt{holdout.weight}, i.e., \(\epsilon\), and \texttt{holdout\ =\ "subset"}
  omits them. For families whose likelihood functions take weights,
  currently \texttt{"gev2"} and \texttt{"gpd2"}, small validation weights are the
  default, with \texttt{holdout.weight\ =\ 0.01}, i.e., \(\epsilon = 10^{-2}\).
\item
  \texttt{approx} and \texttt{nsteps}: \texttt{approx\ =\ "onestep"} approximates training fits by
  \texttt{nsteps} Newton steps from the fit to all data, and
  \texttt{approx\ =\ "quadratic"} uses the quadratic approximation of
  \citet{wood2026ncv}; the default, \texttt{approx\ =\ "exact"}, gives exact training fits.
\item
  \texttt{rho0} and \texttt{rho0.offset}: starting values for \(\boldsymbol\rho\). By
  default, these are the REML estimates from the fit to all data plus
  \texttt{rho0.offset}, which is zero by default.
\end{itemize}

The returned object is of class \texttt{evgam}, and so \texttt{predict()}, \texttt{simulate()},
\texttt{plot()} and \texttt{summary()} can be used as usual, with additional element \texttt{cv}
giving \(\hat{\boldsymbol\rho}\), the maximized criterion, its gradient,
whether its optimization converged, the convergence of training fits and
the folds used. Function \texttt{evgam\_sandwich()} replaces a fit's covariance
matrices, through the following arguments.

\begin{itemize}
\tightlist
\item
  \texttt{type}: \texttt{type\ =\ "full"} gives \(\mathbf V_s\), and
  \texttt{type\ =\ "jackknife"} gives \(\mathbf V_j\).
\item
  \texttt{bias}: \texttt{bias\ =\ TRUE} or \texttt{bias\ =\ "scaled"} adds the unscaled or scaled
  allowance of \(\mathbf V_b\).
\end{itemize}

It can also be applied to \texttt{evgam} objects for which smoothing parameters
were estimated by REML.

For models fitted by the R package mgcv, NCV is available through \texttt{gam()}'s
argument \texttt{method\ =\ "NCV"}, with neighborhoods given by its argument \texttt{nei}
\citep{wood2026ncv}, and \texttt{method\ =\ "QNCV"} replaces each predicted datum's
log-likelihood by its quadratic approximation about the fit to all data. For the covariance matrix of \citet{wood2026ncv} to be computed,
each datum must be given its own neighborhood, e.g., all data in its year,
rather than each year forming a single neighborhood.

\section{Versions of blocked cross-validation for annual maxima}\label{supp-variants}

Table \ref{tab:gev-variants} compares versions of blocked
cross-validation in the simulation study of annual maxima with
\(\xi = 0.15\) of Section \ref{sec-sim}.

\begin{table}[ht]
\centering
\caption{Simulation study of annual maxima, $\xi = 0.15$: versions of blocked cross-validation, compared with exact leave-one-year-out cross-validation through the paired RMSE ratio of $z_{0.01}(x)$ estimates, with 95\% Monte Carlo intervals, and the median absolute difference in $\hat\rho$ for $g_\mu$ and $g_\sigma$; and mean time per fit; exact training fits use $\epsilon = 10^{-2}$ unless stated otherwise.}
\label{tab:gev-variants}
\small
\begin{tabular}{lllrrr}
\hline
Folds & Training fits & RMSE ratio & $\lvert\Delta\hat\rho_\mu\rvert$ & $\lvert\Delta\hat\rho_\sigma\rvert$ & Time (s) \\
\hline
Leave-one-year-out & exact & 1 & 0 & 0 & 79 \\
Leave-one-year-out & two steps & 1.000 (1.000, 1.001) & 0.019 & 0.024 & 41 \\
Leave-one-year-out & one step & 0.997 (0.987, 1.007) & 0.111 & 0.134 & 17 \\
Leave-one-year-out & quadratic & 1.001 (0.998, 1.005) & 0.103 & 0.119 & 13 \\
Five-fold & exact & 1.007 (0.997, 1.017) & 0.221 & 0.305 & 11 \\
Five-fold & one step & 1.012 (0.997, 1.028) & 0.239 & 0.429 & 10 \\
Five-fold & exact, validation data omitted & 1.007 (0.997, 1.017) & 0.207 & 0.297 & 9 \\
Five-fold & exact, $\epsilon = 0$ & 1.007 (0.997, 1.017) & 0.207 & 0.297 & 11 \\
Random splits & exact & 1.014 (0.991, 1.038) & 0.373 & 0.607 & 20 \\
\hline
\end{tabular}
\end{table}

\section{Simulations of threshold excesses}\label{supp-gpd}

These simulations follow Section \ref{sec-sim}, except for steps 3 and 4.

\begin{enumerate}
\def\labelenumi{\arabic{enumi}.}
\setcounter{enumi}{2}
\tightlist
\item
  For each of 50 independent years, simulate two independent events, each
  of which gives an excess at every location, from the Gaussian copula,
  with margins \(GPD(\psi(x), \xi)\).
\item
  Fit \(Y(x) \sim GPD(\psi(x), \xi)\), with \(\log\psi(x) = g_\psi(x)\) and
  \(\xi\) constant, where \(g_\psi\) is a cubic regression spline of rank 30.
\end{enumerate}

Here \(z_p(x)\) is the excess exceeded on average once every \(1/p\) years,
i.e., with exceedance probability \(p/2\) for each event. Two shapes are
used: \(\xi = -0.15\), for which the upper endpoint is far beyond the data,
and \(\xi = -0.4\), for which it is close to the largest data; \(\psi_0\) is
chosen so that \(z_{0.01}(x)\) is about 33.5 on average. NCV is not
considered, as mgcv has no GPD family.

\begin{figure}

{\centering \includegraphics[width=\textwidth,height=0.85\textheight,keepaspectratio]{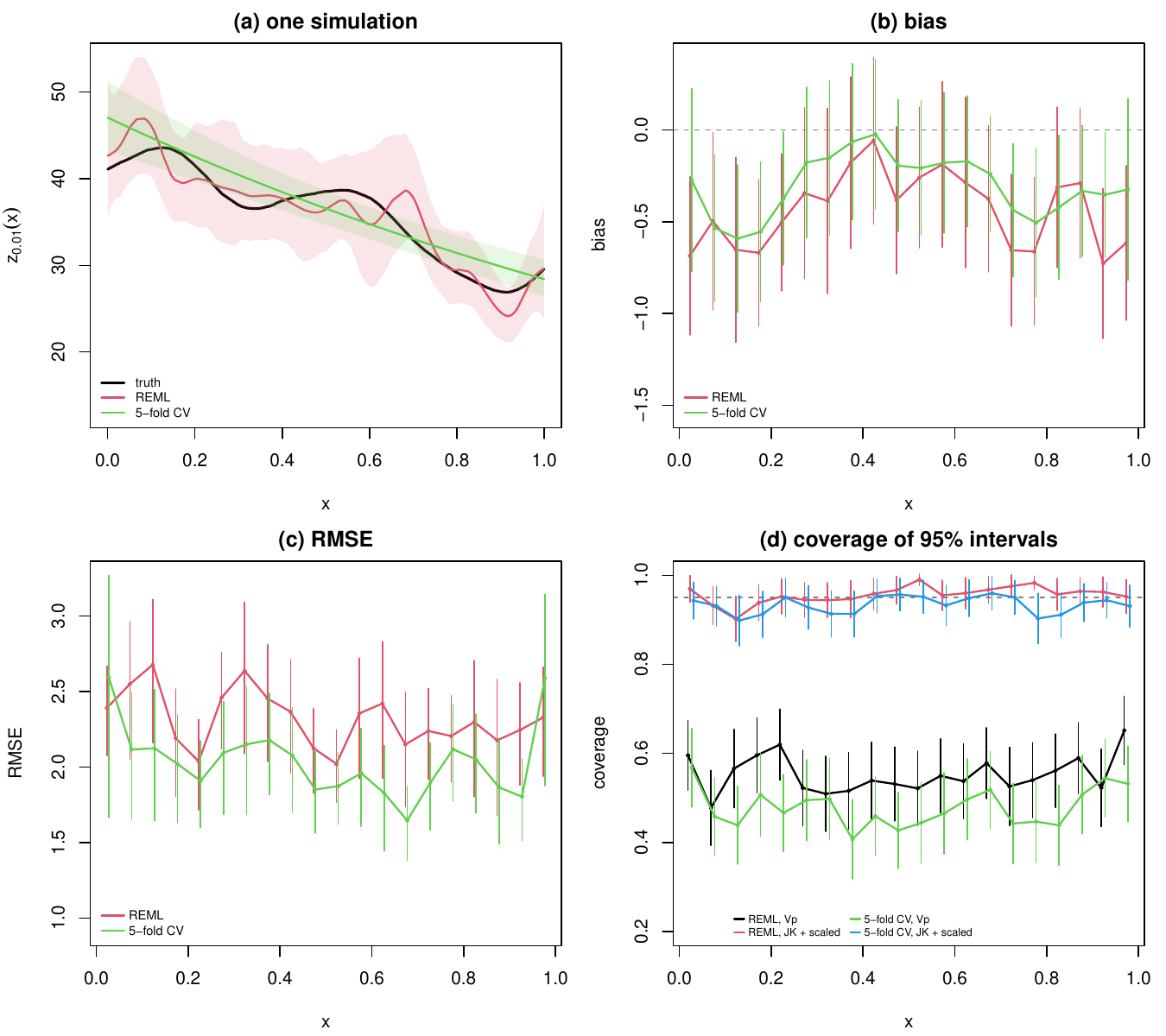} 

}

\caption{Simulation study of threshold excesses, $\xi = -0.15$: (a) true $z_{0.01}(x)$ for a single simulation with its estimates and 95\% confidence intervals, based on $\mathbf V_b$ with the scaled allowance, from REML and five-fold cross-validation with $\epsilon = 10^{-2}$; (b) bias and (c) RMSE of estimates of $z_{0.01}(x)$ against $x$, in bins of width 0.05; and (d) coverage probability of 95\% confidence intervals against $x$, where JK denotes $\mathbf V_b$ with the scaled allowance. Vertical bars give approximate 95\% Monte Carlo intervals.}\label{fig:sim-gpd015}
\end{figure}

\begin{figure}

{\centering \includegraphics[width=\textwidth,height=0.85\textheight,keepaspectratio]{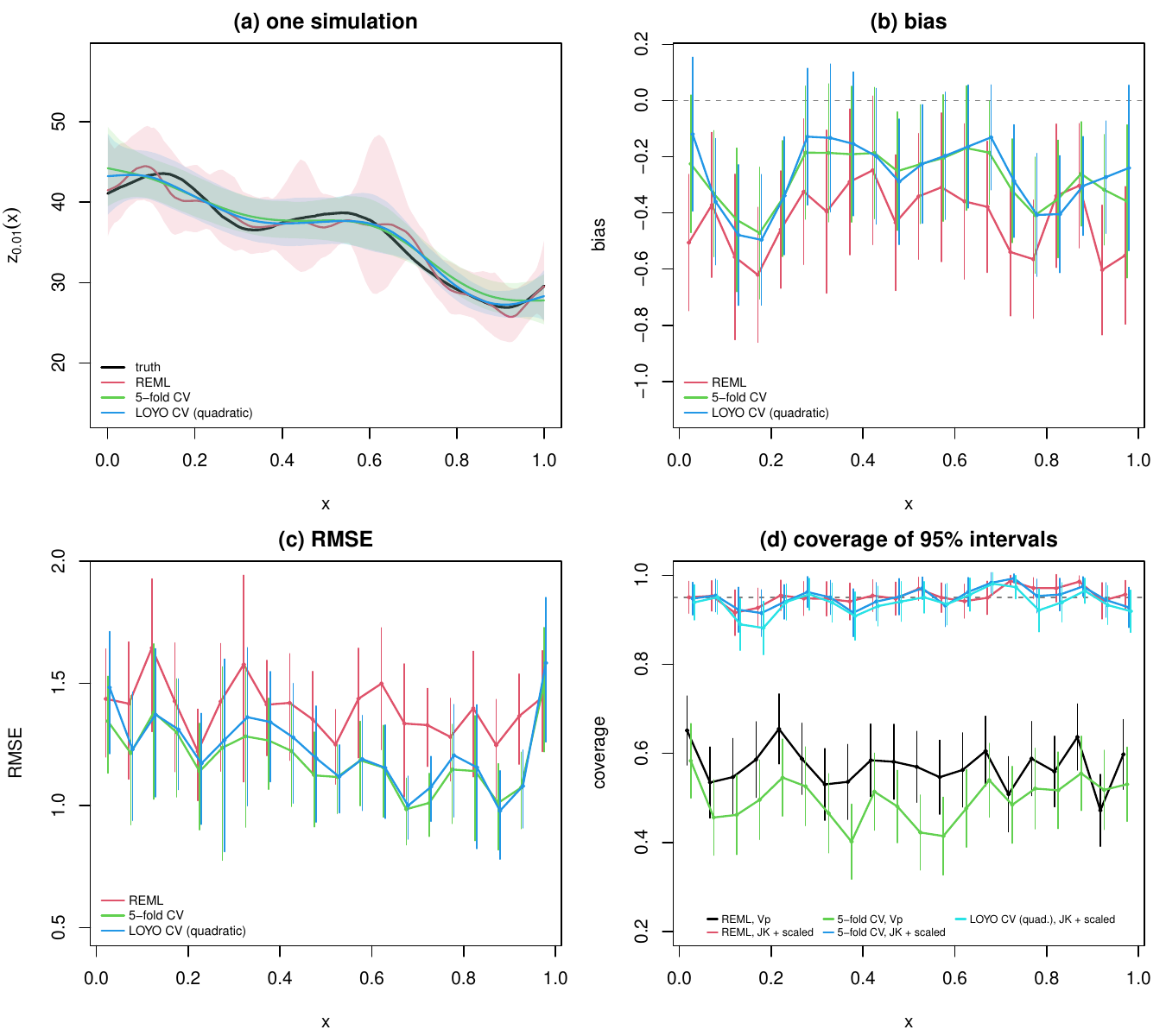} 

}

\caption{Simulation study of threshold excesses, $\xi = -0.4$: (a) true $z_{0.01}(x)$ for a single simulation with its estimates and 95\% confidence intervals, based on $\mathbf V_b$ with the scaled allowance, from REML and five-fold cross-validation with $\epsilon = 10^{-2}$ and leave-one-year-out cross-validation with the quadratic approximation; (b) bias and (c) RMSE of estimates of $z_{0.01}(x)$ against $x$, in bins of width 0.05; and (d) coverage probability of 95\% confidence intervals against $x$, where JK denotes $\mathbf V_b$ with the scaled allowance. Vertical bars give approximate 95\% Monte Carlo intervals.}\label{fig:sim-gpd04}
\end{figure}

\begin{table}[ht]
\centering
\caption{Simulation study of threshold excesses with $\xi = -0.4$: as Table~\ref{tab:bounded}. For REML, coverage is 0.95.}
\label{tab:gpd-bounded}
\small
\begin{tabular}{lrrlc}
\hline
Approach & Fail & Converged & RMSE ratio & Coverage \\
\hline
Validation data omitted & 91 & -- & -- & -- \\
$\epsilon = 0$ & 0 & 24 & 0.881 (0.846, 0.917) & 0.93 \\
$\epsilon = 10^{-4}$ & 0 & 99 & 0.842 (0.813, 0.873) & 0.95 \\
$\epsilon = 10^{-3}$ & 0 & 100 & 0.835 (0.808, 0.864) & 0.95 \\
$\epsilon = 10^{-2}$ & 0 & 100 & 0.834 (0.808, 0.860) & 0.95 \\
Leave-one-year-out, one step & 0 & 62 & 0.846 (0.822, 0.871) & 0.95 \\
Leave-one-year-out, two steps & 0 & 52 & 0.858 (0.833, 0.885) & 0.95 \\
Leave-one-year-out, quadratic & 0 & 99 & 0.843 (0.811, 0.876) & 0.94 \\
\hline
\end{tabular}
\end{table}

For \(\xi = -0.15\), the support rarely constrained training fits, and every
treatment of validation data gave the same estimates; omitting them gave a
criterion that was not finite for only 2 of 100 simulations. Five-fold
cross-validation reduced the RMSE of REML by about 14\%, and coverage with
the scaled allowance was 0.95 for REML and 0.93 for cross-validation
(Figure \ref{fig:sim-gpd015}).

For \(\xi = -0.4\), the findings were the same as for annual maxima
(Table \ref{tab:gpd-bounded} and Figure \ref{fig:sim-gpd04}). Omitting
validation data gave a criterion that was not finite for 91\% of
simulations. With \(\epsilon = 0\), the optimization converged for only 24\%
of simulations, and estimates were about 6\% less accurate than with
\(\epsilon = 10^{-2}\), which always converged, reduced the RMSE of REML by
about 17\%, and took 14 seconds per fit, against 2 seconds for REML. Newton
steps converged for only 52\% to 62\% of simulations, whereas, unlike for
annual maxima, the quadratic approximation was as accurate as exact
training fits. Coverage with the scaled allowance was 0.93 to 0.95 for all
approaches.

The behavior of \(\epsilon\) is illustrated by refitting, with each value of
\(\epsilon\), the one simulation for which \(\epsilon = 10^{-4}\) did not
converge. In three of its five folds, training fits put validation data
close to the boundary of the support, and the smallest value of
\(1 + \xi y/\psi(x)\) among validation data was almost exactly proportional
to \(\epsilon\), as anticipated in Section \ref{app-bounded}, e.g.,
\(7.8 \times 10^{-7}\), \(7.8 \times 10^{-6}\) and \(7.9 \times 10^{-5}\) for
\(\epsilon = 10^{-4}\), \(10^{-3}\) and \(10^{-2}\) in one fold. With
\(\epsilon = 0\), these validation data were on the boundary, where the
largest absolute gradient of \(\ell^{\epsilon}_{(-m)}(\boldsymbol\beta)\) was
between 56 and 407, rather than zero. The gradient of
\(\ell_{\mathrm{CV}}(\boldsymbol\lambda)\) from implicit differentiation was
then of order \(10^{10}\), and central differences with steps 0.1, 0.01 and
0.001 were about \(2 \times 10^2\), \(2 \times 10^3\) and \(2.5 \times 10^4\) in
absolute value, as \(\ell_{\mathrm{CV}}(\boldsymbol\lambda)\) changed sharply
with \(\boldsymbol\rho\). With \(\epsilon = 10^{-2}\), central differences were
consistent with the gradient from implicit differentiation, which was close
to zero, for smaller steps.

\bibliography{refs.bib}

\end{document}